\documentclass[11pt]{article}
\usepackage{amsmath, amssymb, amsthm,graphicx}
\usepackage[margin=1in]{geometry}
\usepackage{graphicx}
\usepackage{cite}
\usepackage{booktabs}
\usepackage{xcolor}
\usepackage{bm}
\usepackage[title]{appendix}
\usepackage{tikz} 
\usepackage{url}
\usepackage{pgfplots}          
\pgfplotsset{compat=1.18}
\usepackage{booktabs}

\theoremstyle{remark}
\newtheorem{remark}{Remark}
\usepackage{hyperref}

\newcommand{\LapG}{\mathbf{L}_G}          
\newcommand{\DegG}{\mathbf{D}_G}          
\newcommand{\src}{g}                      
\newcommand{\esrc}{\mathbf{e}_{\src}}     
\newcommand{\one}{\mathbf{1}}             
\newcommand{\uvec}{\mathbf{u}}            
\newcommand{\dvec}{\mathbf{d}}            
\newcommand{\vvec}{\mathbf{v}}

\newcommand{\Bmat}{\mathbf{B}}
\newcommand{\Ybus}{\mathbf{Y}_{\mathrm{bus}}}
\newcommand{\Ysys}{\mathbf{Y}_{\mathrm{sys}}}
\newcommand{\pinv}{^{+}}
\newcommand{\T}{^{\top}}

\title{Topological Choices for Blackstart: impact on resonances}
\author{Adolfo Anta, Mihai-Teodor Stanusoiu \\
AIT Austrian Institute of Technology}
\date{}

\begin{document}
\maketitle

\section{Introduction}
During the first steps of power system restoration, the grid is progressively energized using a so-called blackstart-capable power plant. During this phase the grid is essentially unloaded, which results into a lightly damped system whose resonances depend on  which lines the operator connects. While damping can be provided by the energizing unit, this is fairly limited in bandwidth and magnitude.  If any of these resonances are  excited (for instance, by switching operations or by the harmonic content of an energizing unit), the resulting overvoltages could damage equipment and lead to surge arrester failures, thereby jeopardizing the whole restoration process~\cite{adibi1992overvoltage,anta2024damping}. Harmonic filters can help to damp passive resonances, but they only for particular topologies, and they consume a substantial amount of reactive power~\cite{grogan2026ar}. 

The lines to be energized at each step are chosen based on a collection of criteria: redundancy, closeness to critical loads, cranking paths to other generation, keeping reactive power balance, etc. But the choice of the topology also affects the dynamic characteristics, and in particular the resonances and damping~\cite{grogan2026ar}. Existing guidance is either full detailed electromagnetic transient (EMT) studies (which can be computationally demanding, as it is a combinatorial problem) or rules of thumb relating the short circuit power of the energizing unit and the reactive power needs of the selected grid. To the best of our knowledge, there is no mathematical understanding connecting topology to resonance placement during grid restoration, and hence no clear intuition on how to select which line to energize to avoid potential adverse resonances.

This paper explores the impact of topologies on the resonances of a transmission grid during the first step of the blackstart (that is, when only one unit is present and has to energize parts of the grid), with the aim at deriving simple rules and recommendations that an operator can take into consideration during grid restoration. This intuition is important for system operators, since uncertainty during grid restoration is high and the restoration plans typically need to be adapted depending on the asset availability and the conditions of the grid.

We focus on the lowest resonance network, which is typically the main source of overvoltages. Indeed, it lies at low harmonic orders, where switching transients or the low harmonic content of the energizing unit concentrate their energy. Building on graph-theoretical results and on eigenvalue perturbation theory, we can derive that resonance location is determined first by the number of lines to be energized (total capacitance), and in second degree by the electrical distance between this capacitance and the source. The contributions of this paper are are:
\begin{itemize}
    \item A closed-form expression for the lowest resonance as a function of the topology and the strength of the energizing unit.
    \item A dimensionless topology indicator $\kappa_1$ that measures how far, electrically speaking, the charging capacitance is located compared to the energizing source.
    \item Clear rules for system operators to help them choose the adequate topologies during restoration, depending on the strenght of the energizing unit.
\end{itemize}

These results yield simple, intuitive guidelines to select the energization topology.

\section{A motivational example}
\label{sec:motivation}
\begin{figure}
    \centering
    \includegraphics[width=\linewidth]{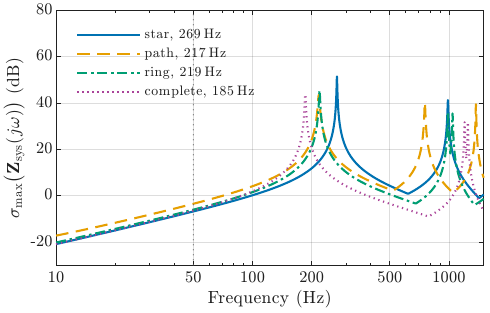}
    \caption{Singular values for a 4-node grid, with different topologies}
    \label{fig:resonances_4_nodes}
\end{figure}

To illustrate the problem, consider a simple 4-bus grid in four topologies: a star, a path, a ring and a complete graph, where all buses are connected to each other. The energizing unit is connected at the hub of the star and at one end of the path (in the ring and the complete graph its location does not matter). The buses are connected by identical 220\,kV overhead lines of 75km, with $L=1.2$mH/km and $C=9.5$nF/km. The energizing unit is a 300MVA synchronous machine, represented by a Th\'evenin equivalent with $x_g=0.30$\,pu on its rating. Fig.~\ref{fig:resonances_4_nodes} shows the largest singular value of the bus impedance matrix of the energized network, $\mathbf{Z}_{\mathrm{sys}}=\Ysys^{-1}$ (source included), that is, the worst-case voltage response to a unit current injection at the buses.

It can be observed that the choice of the topology affect the location of the resonances. Under a star configuration, the energizing unit is well linked to all lines. A path instead is characterized by a fairly long line, so lower resonances are expected. Depending on the expected harmonic injection of other components, the star topology can be considered beneficial as resonances appear at higher frequencies, where they are less likely to be excited. In the following sections, we try to derive analytical expressions that explain this phenomenon, with the aim of providing guidelines on what topology to use to avoid the presence of resonances.

\section{System Modelling}
We consider a balanced three-phase power grid, mainly inductive, modelled as a connected graph $\mathcal{G}$ with $n$ nodes and $M$ lines. Applying the stationary $\alpha\beta$ transformation yields a fully decoupled, block-diagonal admittance matrix, allowing the resonance problem to be analysed using a single, symmetric scalar component. The stationary frame admittance matrix is thus expressed as:
\begin{equation}
    \mathbf{Y}_{\alpha\beta}(s) = \begin{pmatrix} \mathbf{Y}(s) & \mathbf{0} \\ \mathbf{0} & \mathbf{Y}(s) \end{pmatrix}
\end{equation}

The edges of $\mathcal{G}$ are identical $\pi$-sections. Transmission lines of the same voltage level have similar per-length parameters $L'$ and $C'$, but different lengths. Each line is therefore divided into sections of a common length $\ell_s$, and each section is modelled by a nominal $\pi$-section with series inductance $L=L'\ell_s$ and total shunt capacitance $C=C'\ell_s$, split
equally between its two ends. A line of length $d$ then contributes
$p=d/\ell_s$ sections and $p-1$ intermediate nodes. The $n$ nodes of
$\mathcal{G}$ are thus the buses and these intermediate nodes, and its $M$ edges are the sections. For ease of exposition, the examples of Sections~2 to~4 use one section per
line, so that $M$ is the number of lines, while in the realistic grid of Section~\ref{sec:validation} lines are divided into sections of about 10\,km (Remark~\ref{rem:sections}). The resistive part is assumed to be negligible, as unloaded transmission lines barely consume any active power~\cite{grogan2026ar}.

Consequently, the series admittance of a section is defined as
$Y_s(s) = \frac{1}{sL}$, and the shunt admittance at each of its ends is
$Y_{sh}(s) = s\frac{C}{2}$.

Let $\Bmat\in\mathbb{R}^{n\times M}$ be the oriented incidence matrix,
$\LapG=\Bmat\Bmat\T$ the graph Laplacian, $\dvec=|\Bmat|\one_M$ the degree
vector, with $d_i$ being the number of sections connected to node $i$ (which
corresponds to the diagonal of $\LapG$), and $\DegG=\mathrm{diag}(\dvec)$ the
degree matrix. Since every section has two ends, $\one\T\dvec=2M$. Utilizing the graph Laplacian matrix $\LapG$ and the diagonal degree matrix $\DegG$, the nominal nodal admittance matrix of the passive grid is formulated as~\cite{dorfler2018electrical}:
\begin{equation}
\label{eq:Y_bus}
    \Ybus(s) = \frac{1}{sL}\LapG + s\frac{C}{2}\DegG
\end{equation}
Notice that, when the lines are represented by series elements only, the network enters the model solely through its Laplacian. Series-only line models, common in graph-theoretic and small-signal analyses, contain no network resonances in this situation. With $\pi$-sections, the degree matrix enters as well in~\eqref{eq:Y_bus}, since each line also contributes shunt capacitance at its two ends.

The energizing unit, assumed first to be a synchronous machine, is represented at high frequencies by a voltage source behind a  impedance, $Z_g(s) \approx sL_g$, where $L_g$ includes the subtransient impedance and the leakage inductance of the step-up transformer. The mechanical swing dynamics of the machine are neglected, as they are too slow to influence the high-frequency range of interest. For a balanced network and a synchronous machine with negligible subtransient saliency ($x_d''\approx x_q''$), the $\alpha$ and $\beta$ components decouple and are identical, so the analysis reduces to a single scalar network. When the energizing unit is connected, the augmented system admittance matrix governing the natural modes of the network becomes:
\begin{equation}
\label{eq:full_impedance}
    \Ysys(s) = \frac{1}{sL}\LapG + s\frac{C}{2}\DegG + \frac{1}{sL_g}\esrc\esrc\T
\end{equation}
where $\esrc$ is the standard basis vector of the node $\src$ to which the energizing unit is connected.

The resonances of the overall system are then identified by determining the roots of $\det\Ysys(s) = 0$.  The next section analyses how the topology and the energizing unit determine the lowest resonance of the system. Placing this resonance at a higher frequency is generally beneficial when it moves away from the control
bandwidth of grid-forming units and from the dominant transients of the
restoration process. Higher-frequency modes are not, however, inherently
safer: they may exhibit lower damping ratios, and they may still interact
with inner control loops, computation delays, output filters, switching
harmonics or energization transients~\cite{markovic2019understanding}. The aim of this work is to predict where the lowest resonance lies, so
that the operator can decide, for the system at hand, whether to raise or
lower it.

\section{Analysis of the lowest resonance}
To understand the evolution of the resonances as a function of the source, the topology and the line parameters, we start multiplying~\eqref{eq:full_impedance} by $sL$ and setting $s = j\omega$, so that the resonance condition becomes:
\begin{equation}
\det\!\left(\LapG + \frac{L}{L_g}\esrc\esrc\T - \omega^2 \frac{LC}{2}\DegG\right) = 0
\end{equation}
Defining $\lambda = \omega^2 \frac{LC}{2}$ and $k \equiv \frac{L}{L_g}$, this turns into a classic generalized eigenvalue problem:
\begin{equation}
\label{eq:gen_evals}
\left(\LapG + k\,\esrc\esrc\T\right)\vvec_i = \lambda_i \DegG \vvec_i,
\end{equation}
With $L_g \to \infty$, the spectrum includes a zero eigenvalue (the floating all-ones mode, $\LapG\one = \mathbf{0}$), and hence the lowest resonance is at DC. The role of the energizing unit is to lift this mode off zero (through $L_g$) and sets the lowest resonance. We now explore the impact of the line parameters, the source impedance $L_g$ and the topology (as determined by~\eqref{eq:gen_evals}) on the system resonances.

\subsection{The case of extremely weak sources ($L_g \gg L$)}
We start considering the evolution of the first resonance for very weak sources, namely large values of $L_g$. At $k=0$, the lowest resonance for all topologies corresponds to $\lambda_1=0$ (isolated grid), with eigenvector $\vvec_0=\one$ (the network is floating and its total charge is preserved). The source causes this mode to increase and the resulting eigenvalue represents the lowest resonance, which is the focus of this paper. We can differentiate both sides of~\eqref{eq:gen_evals} with respect to $k$ to to evaluate the initial evolution of the generalized eigenvalues, representing the resonances.
\begin{equation}
\left.\frac{d\lambda_1}{dk}\right|_{k=0}
= \frac{\vvec_0\T\esrc\esrc\T\vvec_0}{\vvec_0\T\DegG\vvec_0}
\end{equation}
It is easy to see that the numerator is $(\esrc\T\vvec_0)^2=1$, since $\vvec_0=\one$, and the denominator is the sum of the degrees of the nodes, hence the initial slope is given by:
\begin{equation}
\left.\frac{d\lambda_1}{dk}\right|_{k=0}
=\frac{1}{2M}
\end{equation}
And therefore the resonance for small values of $k$ is:
\begin{equation}
\label{eq:weak}
\lambda_1 \approx \frac{k}{2M}
\quad\Longrightarrow\quad
\omega_1 \approx \sqrt{\frac{2\lambda_1}{LC}}=\frac{1}{\sqrt{L_g MC}}
\end{equation}
That is, for extremely weak sources the first resonance depends on the number of lines to be energized and not in the topology of the grid. The resonance observed is equivalent as if all capacitance would be connected next to the energizing unit, and hence the line inductance $L$ does not play a role. Under this setup, the question of which topology to choose becomes trivial for a system operator. Topology enters here only through $M$: more meshing, while leading to more redundancy during blackstart, also leads to lower $\omega_1$. This corresponds with the common rule of not energizing large capacitances at once using a weak unit. 
It can be easily seen that this result coincides with the well known rule of thumb $\sqrt{S_{sc}/Q_C}$ that estimates the resonance for a unit of short-circuit power $S_{sc}$ and the reactive power $Q_C$ of a capacitance to be energized~\cite{gonen2014electric}.

\subsection{Extension to the general case}
\label{sec:full_analytical_expression}
This result can be leveraged to describe the first resonance for more general setups ($k \gg 0$), considering second order terms influenced by $k$. We describe here the intuition behind this result, and point the interested reader to Appendix~\ref{app:derivation} for details. We characterize the lowest eigenvalue $\lambda_1(k)$ of~\eqref{eq:gen_evals} by a perturbation argument in $k$, in two steps. First, we construct a second-order Taylor approximation for $\lambda_1(k)$ around $k=0$. Second, because the truncated Taylor polynomial becomes decreasing and eventually negative as $k$ grows, whereas $\lambda_1$ is positive, increasing and bounded for all $k>0$, we replace it by the Pad\'e approximant with the same coefficients. Pad\'e approximants are known to provide better approximations than Taylor series. 
Let
\begin{equation}
\uvec=\esrc-\frac{\dvec}{2M},\qquad
\kappa_1=\uvec\T\LapG\pinv\uvec,
\label{eq:kappa}
\end{equation}
where $\LapG\pinv$ is the Moore--Penrose pseudoinverse of
$\LapG$. The variable $\kappa_1>0$ depends on the topology and on the location of the energizing bus, but not on
the source. Then, the first resonance in the grid can be approximated by:
\begin{equation}
\label{eq:approx_resonance_formula}
\omega_1\ \approx \frac{1}{\sqrt{(L_g+\kappa_1 L)\,M C}},
\end{equation}
The lowest resonance is thus that of a series circuit: the source
inductance $L_g$ and the effective network inductance $L_{\mathrm{eff}}=\kappa_1 L$ in
series with the total charging capacitance. In other words, the resonance seen during blackstart is set by the charging capacitance to be energized and the electrical distance between the unit and this capacitance, represented by $\kappa_1$. This formula tells us clearly how the number of lines $M$, the grid topology (via $\kappa_1$) and the line parameters $L$ and $C$ determine the resonance of interest. 

The value of $\kappa_1$  appears as a multiplier of the line inductance and depends on two topological factors: graph redundancy (e.g., meshing vs. radial, reflected by $\LapG$ and $\dvec$) and the point of connection of the energizing unit (via $\esrc$). Lower values of $\kappa_1$ ensure tight electromagnetic coupling,  leading to higher resonance values. On the other hand, large values of $\kappa_1$ imply low resonances; moreover, in this case the energizing unit's impedance may not be able to influence much the lowest resonance. Indeed, high line impedance "shields" the remote grid nodes from the energizing unit. 
Notice however how the role of $M$ is more relevant; the number of lines is the main criterium to determine the location of the first resonance. It is also possible to derive expressions for $\kappa_1$ for generic grids that helps us understand how it scales for large grids, see Appendix~\ref{ap:kappa}.

\begin{remark}
For a relatively small grid, we can actually compute the generalized eigenvalues analytically for certain topologies, and see how the aforementioned formula coincides with the Taylor approximations of the exact formulas. The closed-form lowest eigenvalue in star and mesh topologies from Section~\ref{sec:motivation} are given by:
\begin{equation}
\lambda_{1,\text{star}} = \frac{(6+k) - \sqrt{k^2 + 36}}{6}
\end{equation}
\begin{equation}
\lambda_{1,\text{mesh}} = \frac{(4+k) - \sqrt{k^2 + 4k + 16}}{6}
\end{equation}
Their Taylor expansions are
$\lambda_{1,\mathrm{star}}=\frac{k}{6}\big(1-\frac{k}{12}\big)+\mathcal{O}(k^4)$
and $\lambda_{1,K_4}=\frac{k}{12}\big(1-\frac{3k}{16}\big)+\mathcal{O}(k^3)$.
These coincide with~\eqref{eq:app_evals_taylor} for $M=3$, $\kappa_1=1/12$ and $M=6$, $\kappa_1=3/16$, respectively. 
\end{remark}
\begin{remark}
    The parameter $k$ compares the inductance of the $\pi$-section with that of the source. In general energizing units are smaller than the network they need to energize. For typical high voltage lines and blackstart-capable power plants, the range can go from $k= 0.03$ to $0.6$, increasing monotonically with the rating of the energizing source.
\end{remark}

\subsection{Numerical examples}

\begin{figure}
    \centering
    \includegraphics[width=.7\linewidth]{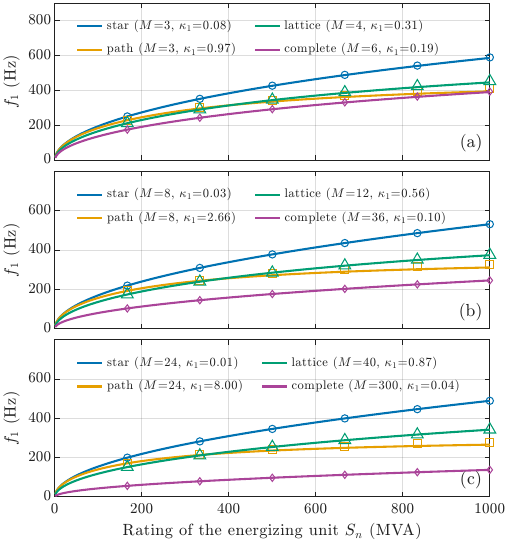}
\caption{Lowest resonance versus source strength. Solid lines: exact;
markers: closed-form estimate from~\eqref{eq:approx_resonance_formula}.}   
    \label{fig:resonances_3grids}
\end{figure}

We verify the accuracy of~\eqref{eq:approx_resonance_formula} and its implications in 3 grids of different sizes, namely a 4-node, a 9-node and a 25-node grid (2×2, 3×3 and 5×5 lattices), with the same line parameters as in Section~\ref{sec:motivation}, and lines of 50, 25 and 10km. Figure~\ref{fig:resonances_3grids} shows the evolution of the frequency of the lowest resonance for different ratings of the energizing unit. Line lengths for each grid have been adapted to keep it realistic. Consistently, for all examples, the star topology exhibits the highest values, while meshed topologies are characterized by the lowest resonances, since it energizes by far the most lines. This is the first order effect described in Section~\ref{sec:full_analytical_expression}. Meanwhile, path and lattice topologies lie in between, with their relative order depending on the unit rating. For weak sources (low values of $S_n$), the effect of the topology is limited, and the resonance is impacted mainly by the number of lines $M$. Hence, both star and path start close to each other. 
 

Many previous interpretations can be verified in these plots. For instance, the star and the path topologies have the same number of lines, and hence the same capacitance to be energized, but very different values of $\kappa_1$. The contrast is very clear in the 25-bus panel, where both have
exactly $M=24$ lines but $\kappa_1$ differs several orders of magnitude (from $0.010$ to $8$); at 1000 MVA, the star resonates at 490 Hz and the path at 266 Hz. For small grids, the number of energized lines largely determines the resonance, and the arrangement of the lines has a limited impact; as the grid grows, the
electrical distance between the source and the capacitances becomes
as important as the number of lines, and for long radial configurations it
dominates.

The 4-bus lattice shows the two effects ($M$ and $\kappa_1$) in competition: it has one line more than the path, but a more compact arrangement. For weak sources the
additional capacitance dominates, and its resonance lies below the one of the path topology;
for stronger sources the opposite holds. Section~\ref{sec:addline} extends this analysis.

In the case of the large grid, we can see how for path topologies, having a stronger energizing unit does not help, as $\kappa_1$ dominates the location of the resonance. The network inductance $\kappa_1L$ then exceeds the source inductance, and a stronger energizing unit barely raises the resonance.  In this regime, the effective remedy is to add lines that shorten the electrical distance between the source and the charging capacitance. The
25-bus lattice illustrates exactly this point: despite having 40 lines instead of 24, it exhibits higher resonance frequencies than the path for units above 350 MVA. At realistic large scales, compactness of the topology may matter as much as the total amount of lines energized. At small $n$, $M$ dominates, and the impact of the topology is limited; as $n$ grows, $\kappa_1$ starts playing a dominant role. 



The analytical formula from~\eqref{eq:approx_resonance_formula} agrees with the exact eigenvalues to within $1.6\%$
in all cases except the paths, where it overestimates the resonance by
less than $5\%$. 


\subsection{Energizing an additional line}\label{sec:addline}

We now analyse how these results translate into actionable guidelines for a
system operator to decide which line to energize next during a restoration process. According
to~\eqref{eq:approx_resonance_formula}, an additional line has two effects:
it always adds charging capacitance, which increases $M$ and lowers
$\omega_1$, and it changes the electrical distance $\kappa_1$ between the
source and the capacitance, which may increase or decrease $\omega_1$.
\begin{itemize}
    \item Energizing lines to new buses: a line that extends the network radially never
increases the dominant resonance. Intuitively speaking, energizing a new bus would never reduce the total capacitance seen by the energizing unit, regardless of the location of this new bus, as it cannot shorten the electrical distance between the already-energized capacitance and the energizing unit. Formally speaking, this fact can be proven using the Rayleigh-Ritz theorem, which characterizes the smallest eigenvalue (which is out of the scope of this paper). This holds regardless of the strength of the energizing unit.

\item Energizing lines between energized buses: using~\eqref{eq:approx_resonance_formula}, we can derive a condition under which closing a loop increases the resonant frequency: an
additional line raises $\omega_1$ if and only if it reduces the product
$(L_g+\kappa_1L)M$. If the line adds $\Delta M$ sections and changes
$\kappa_1$ by $\Delta\kappa_1$, this is the case when
\begin{equation}
\frac{\Delta M}{M}<\frac{-\Delta\kappa_1\,k}{1+(\kappa_1+\Delta\kappa_1)\,k}.
\label{eq:addline}
\end{equation}
 the left-hand side of that condition is always positive, so the resonance only can go up when $\Delta \kappa_1<0$, that is, the new added line reduces the overall electrical distance. 
 For example, closing the 4-bus path of Fig.~\ref{fig:resonances_3grids}(a) into a ring adds a third more charging
but reduces $\kappa_1$ substantially from 0.97 to 0.31; by~\eqref{eq:addline}, the ring
has a higher resonance frequency compared to the path for $k>0.60$.

\end{itemize}

Therefore, meshing does not necessarily raise the dominant resonance, and its impact depends on the source strength. For grids energized by weak sources (low $k$, and $\kappa_1k\ll1$, see Appendix~\ref{app:derivation}), closing tie-lines may be detrimental; the addition of line charging capacitance (larger values of $M$) outpaces the topological benefits (lower values of $\kappa_1$), lowering the resonance frequency into potentially dangerous ranges. However, with strong sources the electrical topology becomes the limiting factor. Here, closing strategic tie-lines successfully shortens the electrical distance between the energizing unit and the grid capacitance, hence it reduces substantially the value of $\kappa_1$, moving the resonance to higher frequencies (see Section~\ref{sec:ieee39} for further details). In the case of a star grid energized at its central node (where all nodes are already connected directly to the energizing unit), every added line lowers $\omega_1$, regardless of the source strength, since $\kappa_1$ cannot get smaller.

\subsection{Moving beyond the first resonance}\label{sec:interlacing}
While the main focus of the paper is on the first resonance (the one we believe may be most dangerous), it is also possible to say something about the higher resonances. Since $\frac{L}{L_g}\esrc\esrc\T$ is a rank-1 perturbation on $Y_{bus}$, by using Weyl's interlacing inequalities for generalized eigenvalues, you can symbolically bound how much the resonance frequencies shift when the generator's internal inductance $L_g$ interacts with different topologies. The grid natural eigenvalues $\mu$ determine the upper and lower bounds for each system eigenvalue $\lambda$:
\begin{equation}
\mu_{j-1}\le\lambda_j\le\mu_j,\quad j=1,\dots,n-1,\qquad
\lambda_n\ge\mu_{n-1}.
\label{eq:interlacing}
\end{equation}
Every resonance of the energized system is
therefore confined to a band delimited by two consecutive resonances of the
open-circuited network, and the energizing unit determines only where within
its band each resonance lies, rising from the lower bound as the source becomes
stronger; only the highest resonance is unbounded. In particular,
$\lambda_1\le\mu_1$: no inductive energizing unit, whatever its technology or
strength, can raise the dominant resonance above the first internal resonance
of the network. For weak sources this bound is conservative, and therefore not very informative.

The distribution of the grid resonances $\mu$ is well understood in graph theory. Meshed and symmetric topologies concentrate the resonances around a narrow range, while
elongated grids spread them. In a complete graph (fully meshed), all nonzero eigenvalues coincide at $n/(n-1)$; in the star, $n-2$ of them coincide; in paths and rings they are distributed in a wide range.

This concentration has two opposite implications. On the one hand, a concentrated spectrum presents few distinct frequencies that harmonic sources must avoid, and damping (e.g., provided by a grid-forming unit), can be
targeted at a narrow frequency range. On the other hand, concentration arises from repeated eigenvalues, and an eigenvalue of multiplicity $m$ contributes
at least $m-1$ modes with zero participation at the energizing bus. These modes are neither excited nor damped by
the energizing unit.


\subsection{Location of the energizing unit}
Deriving the optimal location of the energizing unit is not the main focus of this paper (and it is typically chosen according to other criteria, mainly availability of the blackstart-capable power plants); indeed, a system operator has quite some flexibility in choosing the grid topology at each step during the restoration process, but when it comes to choosing the energizing units the number of options is very limited. Nonetheless, our analysis provides also intuition on the choice of the location. The expression in~\eqref{eq:approx_resonance_formula} tells us that the unit's location only influences the parameter $\kappa_1$, since it is a proxy for the grid topology. Hence both topology and the location of the energizing nodes affect the resonances via $\kappa_1$. 

A location of the energizing unit that minimizes the electrical distance of the capacitance to charge also minimizes the values of $\kappa_1$, leading to larger resonance values. For instance, in a star topology, moving the energizing unit from the hub or central node to a leaf node leads to much higher values of $\kappa_1$. In the case of our simple 4-node grid, $\kappa_1$ moves from $1/12$ to $3/4$, lowering the first resonance by around 9\% for $k=0.3$. At the same time, the location of the unit plays a role in the ability of damping these resonances (through controllability, observability and participation factors), so choosing a location depends on many factors, and will be explored in future work.
%



\subsection{From SM to GFM}
So far we considered the energizing unit to be equipped with a synchronous machine, which allowed us to consider the simple model in~\eqref{eq:full_impedance}. In the case of GFMs, both the effective resistance and inductance can be seen as frequency dependent, being shaped by the internal control loops of the power converter (current loops, virtual impedance, etc.). It is well-known that inner loops can interact with line dynamics causing instabilities, but at the same time the impedance of the energizing converter can be shaped, thereby providing damping or shifting resonances. In that sense, the parameters of the inner loops represent a tuning knob that allows us to shift resonances. At the same time, GFM units are often smaller than typical conventional blackstart-capable power plants, which implies larger unit inductances $L_g$ and hence lower resonances. This is however an effect of lower ratings and not of technology constraints. In fact, unlike SMs working in under-excitation mode, GFMs reactive provision is only limited by its rating~\cite{grogan2026ar}.

It can be easily seen that the previous framework is still applicable here, where only the source impedance changes. Replacing the Thevenin $\frac{1}{sL_g}$ with $Y_{\mathrm{GFM}}(s)$, we can rewrite the new system dynamics as before, since it is still a rank-one term at node $\src$: $$\tilde{\mathbf{Y}}_{\mathrm{sys}}(s) = \frac{1}{sL}\LapG + s\frac{C}{2}\DegG + Y_{\mathrm{GFM}}(s)\,\esrc\esrc\T$$
If the impedance is mainly inductive at the resonant frequencies, we can write $Y_{\mathrm{GFM}}(s) \approx 1/jX(\omega)$. Defining $L_g^{\text{eff}}(\omega) = X(\omega)/\omega$, we can use the same approach to derive a similar expression, where now the effective impedance becomes
\begin{equation}
\label{eq:resonance_GFM}
    \omega_1 = \frac{1}{\sqrt{\big(L_g^{\text{eff}}(\omega_1) + \kappa_1 L\big)MC}}
\end{equation}
In this case, it is a fixed-point equation that can be solved once the converter impedance is known. For instance, in the case of a virtual-admittance control strategy, $L_g^{\text{eff}}$ is roughly flat in the frequency range below the dominant resonance~\cite{vidal2023gridforming,rosso2021gridforming}. In any case, the impact of the network-relevant quantities $M$ and $\kappa_1$  carry over to the scenario of GFM-based energization, as dictated by~\eqref{eq:resonance_GFM}.

Finally, while a fully decoupled SISO analysis is exact in the case of SGs, here it only represents an approximation that is fairly accurate for standard control strategies~\cite{wang2018unified}.

\subsection{Extension to non-homogeneous lines}\label{sec:hetero}

So far all lines were assumed to have the same per-length parameters, which can be a good approximation for overhead lines of a given voltage level. This no longer holds when the network contains cables. Cables tend to not be energized during the first steps of the reenergization process, due to their high capacitive demand. Nonetheless, our framework can be generalized to cover this case. Lines and cables can still be divided in $\pi$-sections. Let section~$e$ have a series inductance
$L_e$ and a total shunt capacitance $C_e$, split equally between its two ends. The graph Laplacian is replaced by the weighted Laplacian $\mathbf{L}_{\Gamma}=\Bmat\,\mathrm{diag}(L_1^{-1},\dots,L_M^{-1})\,\Bmat\T$, the degree vector $d$
by the vector of capacitances $\mathbf{c}=\tfrac12|\Bmat|\,(C_1,\dots,C_M)\T$ (where $|\Bmat|$ is the entrywise absolute value of $\Bmat$), and
$MC$ is replaced by the total charging capacitance $C_{\mathrm{tot}}=\sum_eC_e$. With
$\uvec=\esrc-\mathbf{c}/C_{\mathrm{tot}}$, we obtain a similar expression for the first resonance:
\begin{equation}
\omega_1\approx\frac{1}{\sqrt{(L_g+L_{\mathrm{eff}})\,C_{\mathrm{tot}}}},
\qquad L_{\mathrm{eff}}=\uvec\T\mathbf{L}_{\Gamma}\pinv\uvec .
\label{eq:hetero}
\end{equation}
The derivation of Section~\ref{sec:full_analytical_expression} and
Appendix~\ref{app:derivation} holds for this case, \textit{mutatis mutandis}, since it only uses that the matrix on the left side is a
Laplacian plus a term at the energization bus, and that the matrix on the right side is diagonal and positive. For identical
lines, $L_{\mathrm{eff}}=\kappa_1L$ and $C_{\mathrm{tot}}=MC$, and~\eqref{eq:hetero} reduces to~\eqref{eq:approx_resonance_formula}.

The interpretation of this approximated formula extends to this case. For weak sources, the dominant
resonance is set by the total charging capacitance, that is,
$\omega_1\approx1/\sqrt{L_gC_{\mathrm{tot}}}$ as in~\eqref{eq:weak}. In the general case, $L_{\mathrm{eff}}$ measures the
electrical distance between the source and the  capacitance to be energized. A cable therefore lowers the dominant resonance more when it appears behind long lines than when it is close
to the source, and closing lines that shorten the path to it reduces $L_{\mathrm{eff}}$, similar to how meshing reduces $\kappa_1$ in the case of homogeneous line parameters. Following this discussion, it is clear that cables energized far away can significant lower the resonance; for stronger sources,  it may be preferable to energize cables only when they are close to the source or once meshing has shortened the path to them.



\section{Case study: restoration of the IEEE 39-Bus system}\label{sec:ieee39}
\label{sec:validation}

We move now beyond simple grid models and assess~\eqref{eq:approx_resonance_formula} on the IEEE 39-bus
system~\cite{athay1979practical}, with its original 60\,Hz, 345\,kV data~\cite{zimmerman2011matpower}. Generator~30 is the blackstart unit and energizes bus~2. All loads, the other generators and all other transformers are disconnected, so that the energized network consists of transmission lines only. The unit is rated 300\,MVA, with $x_g=0.30$\,pu on its rating.

The data set specifies the series reactance and the charging susceptance of
each line, but not its length. We infer the lengths from the electrical length, using the median per-length parameters of the system
(0.99\,mH/km and 11.6\,nF/km). Each line is divided into $\pi$-sections of about 10\,km, 193 sections in total.

\subsection{Accuracy of the analytical approach on energized subgrids}\label{sec:ieee39}

To assess the accuracy of~\eqref{eq:approx_resonance_formula} on a realistic grid, we consider 100 subgrids, each a connected set of lines grown at random from bus~2. The subgrids contain betwen 2 to 11 lines, with $Q_C$ between 40 and 150\,MVAr and $\kappa_1k$ between 0.02 and 0.30. The exact dominant resonance is obtained from the eigenvalues of a state-space model of each subgrid, built with STAMP~\cite{stamp}. Losses shift the dominant resonance by less than 0.013\%, which justifies the modelling assumptions in this paper. 

\begin{remark}[Line sections]\label{rem:sections}
The sections need not be exactly equal. Line lengths are not multiples of
$\ell_s$, so in practice a line of length $d$ is divided into
$p=\max\{1,\mathrm{round}(d/\ell_s)\}$ equal sections, and lines shorter than
$1.5\,\ell_s$ remain a single section. With $\ell_s=10$\,km, the sections of
the IEEE 39-bus system then range from 7.8 to 14.8\,km. This has no visible
effect on the result: with $p=\lceil d/\ell_s\rceil$ instead (sections of 6.9
to 10\,km), 90\,\% of the errors of~\eqref{eq:approx_resonance_formula} lie
within $\pm0.6\,\%$ instead of $-0.8$ to $+0.7\,\%$, with the same median and
the same maximum. The purpose of the sections is to make the edges of
$\mathcal{G}$ comparable, not to refine the line model: for the dominant
resonance, the exact value changes by less than 1\,\% (median 0.14\,\%) when
the lines are divided into 10\,km sections instead of being represented by one
$\pi$-section each, whereas the higher modes require finer sections.
Applying~\eqref{eq:approx_resonance_formula} directly to one $\pi$-section per
line, with averaged $L$ and $C$, would instead treat a 199\,km line and an
8\,km line as the same edge, and gives errors of up to 4.9\,\%.
\end{remark}
\begin{figure}[!t]
\centering
\includegraphics[width=\columnwidth]{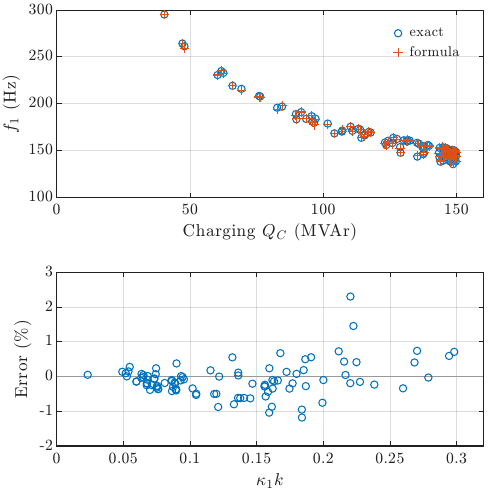}
\caption{Dominant resonance of 100 energized subgrids of the IEEE 39-bus
system. Top: exact
value (eigenvalues of the state-space model, circles) and
formula~\eqref{eq:approx_resonance_formula} (crosses) versus the charging $Q_C$. Bottom:
relative error of~\eqref{eq:approx_resonance_formula} versus $\kappa_1k$. }
\label{fig:ieee39}
\end{figure}

Fig.~\ref{fig:ieee39} compares the formula and the exact value of the resonances. The formula is within 1\,\% of the exact value for 96 of the 100 subgrids and within 1.5\,\% for 99, despite the grid not having uniform values of $L$ and $C$. The error grows with $\kappa_1k$, as expected from the Pad\'e approximation (Appendix~\ref{app:derivation}): it stays below 0.5\,\% for $\kappa_1k<0.1$ and below 1.2\,\% for $\kappa_1k\le0.2$. 

\subsection{Impact of the next line on the dominant resonance}\label{sec:nextline}

\begin{figure}[!t]
\centering
\includegraphics[width=\columnwidth]{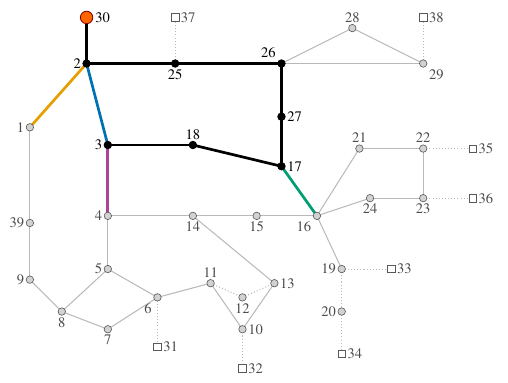}
\caption{IEEE 39-bus system: energized cranking path (black) from
generator~30 (orange) and the four candidate next lines (colours) of
Section~\ref{sec:nextline}. Grey: lines not energized; dotted: transformers;
squares: generators.}
\label{fig:ieee39grid}
\end{figure}

In line with Section~\ref{sec:addline}, we now explore how the rules herein derived can be applied to decide which line to energize next during a restoration process. Generator~30 has
energized the cranking path 2--25--26--27--17--18--3, six lines with a total length of 301km  (see Fig.~\ref{fig:ieee39grid}, lines in black).  Four candidates are considered for the next step: closing the loop with line 2--3, back to the source, or extending the network
radially with line 3--4 at the far end of the path, line 16--17 at its middle,
or line 1--2 at the source bus. The energizing unit is a synchronous machine
with $x_g=0.3$\,pu, whose rating $S_n$ is varied from 10 to 1000\,MVA, from a
very weak to a strong source. As in
Section~\ref{sec:ieee39}, the exact dominant resonance is obtained from the
STAMP model, and~\eqref{eq:approx_resonance_formula} is evaluated on the network of
10\,km sections.

\begin{figure}[!t]
\centering
\begin{minipage}[b]{0.49\textwidth}\centering
\includegraphics[width=\columnwidth]{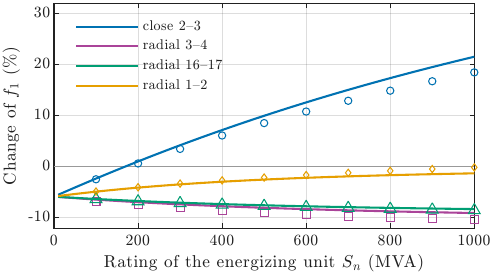}
\par\vspace{1pt}{\footnotesize (a)}
\end{minipage}\hfill
\begin{minipage}[b]{0.49\textwidth}\centering
\includegraphics[width=\columnwidth]{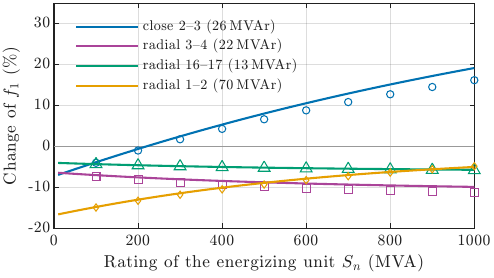}
\par\vspace{1pt}{\footnotesize (b)}
\end{minipage}
\caption{Change of the dominant resonance caused by each candidate line of
Fig.~\ref{fig:ieee39grid}, versus the rating of the energizing synchronous
machine. (a) Every candidate rescaled to add the same amount of reactive power; (b)
actual lines, with the charging they add. Lines: exact; markers:
formula~\eqref{eq:approx_resonance_formula}.}
\label{fig:nextline}
\end{figure}

The four candidate lines differ largely in length and charging, from 13\,MVAr for 16--17 to 70\,MVAr for 1--2, so their effects combine how much capacitance is added and where. For didactic purposes and to separate the two effects, we first rescale each candidate line in length, with its per-length parameters unchanged, so that each line adds the same charging of 20\,MVAr. Fig.~\ref{fig:nextline}(a) shows the resulting change of the dominant resonance.

For a weak source, the four candidates lower $f_1$ by the same amount,
$-5.8\,\%$. This is the weak-source result~\eqref{eq:weak}: $f_1$ is
inversely proportional to the square root of the charging, so only the
amount of charging added matters, not its location.

As the source becomes stronger, the candidates separate according to where
they place the capacitance relative to the source:
\begin{itemize}
\item Closing the loop 2--3 is the only option that raises $f_1$ for large energizing units (greater than 168MVA), as it
shortens the electrical distance between the source and the whole path. This agrees with the criterion of Section~\ref{sec:addline}. The loop in fact reduces $\kappa_1$ from 10.3 to 2.9.
\item Line 1--2, connected next to the source bus, reduces the resonance slightly for large units. ($-1.3\%$). The extra capacitance connected there hardly affects the resonance. 
\item Lines 3--4 and 16--17 add capacitance far from the source. 
In this case, choosing one line or the other one does not impact the resonance, as both of them are relatively far away.
\end{itemize} 

The candidates thus fall into two groups. A line to a new bus never raises the
dominant resonance, as shown in Section~\ref{sec:addline}. Only a line between two energized buses can raise $f_1$, and only in the case of a strong source.

We now recover the original IEEE-39 bus system with the actual lines, and show the impact on $f_1$ in Fig.~\ref{fig:nextline}(b). Here the amount of charging of each line has a clear impact on the resonance as well. The lines add between 13 and 70MVAr, so even for a weak source their effects already differ substantially (from $-4.1\%$ for 16-17 to $-16.6\%$ for 1-2 at 10MVA). Line 1-2, with the largest charging, is then by far the worst candidate. For a strong source however this option becomes fairly similar to connecting lines 3-4 and 16-17, despite its capacitive needs. Closing 2-3 pushes the lowest resonance $f_1$ into higher frequencies for units above 221MVA. The ranking of the candidates therefore depends
on the source: with a weak source, the line with the least charging is
preferable regardless of its location; with a strong source, location
plays a more relevant role, and lines that reduce the distance between the capacitance and the unit are preferable, in particular loops that shortcut long paths.

\subsection{Time-Domain Validation}\label{sec:timedomain}
\begin{figure}[!t]
\centering
\includegraphics[width=\columnwidth]{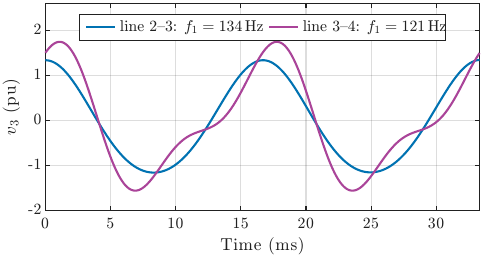}
\caption{Time-domain simulation for two possible topologies.}
\label{fig:harmonic}
\end{figure}

We now show how these results appear in the time domain. We return to the cranking path of Section~\ref{sec:nextline}, energized by a 300MVA source
and consider two possible line connections: the loop 2-3, which raises the dominant
resonance, or the radial line 3--4, which lowers it. 
The disturbance considered is an injection at the energizing unit of a second harmonic of 2\% amplitude, a test excitation chosen close to these resonances. Starting from a de-energized
network, the simulation runs for 1s, until the voltages are periodic, and Fig.~\ref{fig:harmonic} shows the last two cycles of the voltage at bus~3.

The dominant resonance lies at 134.4Hz after closing 2-3 and at 120.6Hz after energizing 3-4. As mentioned before, the losses do not move the dominant resonance, and the losses
damp it only weakly, with damping ratios of 0.7 and 2.0\%. With line 3-4, the dominant resonance is close to the second harmonic, and the harmonic component is 29 times larger at bus~3 than in the source voltage. The harmonic also skews the waveform. With the loop 2--3, the same harmonic is amplified only about five times at bus 3, and the voltage remains nearly sinusoidal. 

Raising the resonance is not automatically safer, though. With a 1000\,MVA unit, closing 2--3 moves the dominant resonance to 223\,Hz, close to the fourth harmonic, which could be excited by the inrush of transformers energized later.In both cases, formula~\eqref{eq:approx_resonance_formula} describes  the evolution of the resonance, and therefore which harmonics the next line may amplify.

\section{Discussion, limitations of our approach and future work}
This paper has explored how the chosen topology affects the resonances of a power grid during the early stages of grid restoration, coming up with simple rules for a system operator.
The dominant resonance is determined first by the number
of lines to be energized, that is, by the total charging capacitance, and in second degree by the electrical distance between this capacitance and the energizing unit, measured by $\kappa_1$. The weight of the second factor grows with the strength of the unit: for weak units the amount of charging dominates, whereas for strong units compact topologies, and loops that shorten
long paths, raise the resonance. Both quantities are easy to compute and explain how each restoration step moves the resonance. Several questions remain open:
\begin{itemize}
    \item Damping: this work addresses the location of the first resonance frequency, but its amplitude is determined by the resistive component of the lines and the impedance of the energizing source. We have explored how the topology modifies the location of this frequency, but it may affect damping as well. In particular, under certain topologies it may not be possible to damp certain oscillations, either from the unit or other components (such as loads).
    \item Shunt reactors and loads and several energizing units. All of them add inductances to ground, which are again positive semidefinite rank-one terms in~\eqref{eq:gen_evals}. Using the same ideas, we can see that they can only raise the eigenvalues. The resonances computed here represent a lower bound. The derivation of Appendix~\ref{app:derivation} can be extended to these elements, replacing the source inductance by the parallel combination of all inductances to ground, which would also indicate where reactors are most effective.
    \item Transformers. The step-up transformer of the energizing unit is part of $L_g$. Transformers inside the network add a series leakage inductance without capacitance, which fits the formulation of Section~\ref{sec:hetero}. Inrush currents, however, makes transformers the main source of low-order harmonics during restoration, and can cause overvoltages~\cite{adibi1992overvoltage}. Modelling the nonlinear interaction between inrush and resonance is left for future work.
\end{itemize}

\begin{appendices}

\setcounter{equation}{0}
\renewcommand{\theequation}{A.\arabic{equation}}

\section{Analytical expression for the lowest resonance}\label{app:derivation}
First, we expand $\lambda_1(k)$ around $k=0$ and obtain its first two Taylor coefficients. Throughout, $\mathbf{d}=\mathbf{D}_G\mathbf{1}$ denotes the degree
vector, with $\mathbf{1}^\top\mathbf{d}=2M$. We write the eigenvector and eigenvalue as power series in $k$,
\begin{equation}
\mathbf{v}(k)=\mathbf{1}+k\,\mathbf{v}_1+k^2\,\mathbf{v}_2+\dots,\qquad
\lambda_1(k)=a\,k+b\,k^2+\dots
\end{equation}
Substituting into~\eqref{eq:gen_evals}, the terms of order $k$ and $k^2$ must balance separately. The terms of order $k^0$ give $\mathbf{L}_G\mathbf{1}=\mathbf{0}$, which holds trivially; the terms for order $k$ and $k^2$ give:
\begin{align}
\mathbf{L}_G\mathbf{v}_1+\esrc&=a\,\mathbf{d},\label{eq:B1}\\
\mathbf{L}_G\mathbf{v}_2+(\mathbf{v}_1)_{\src}\,\esrc
&=a\,\mathbf{D}_G\mathbf{v}_1+b\,\mathbf{d}.\label{eq:B2}
\end{align}
Premultiplying~\eqref{eq:B1} by $\mathbf{1}^\top$ eliminates $\mathbf{v}_1$,
since $\mathbf{1}^\top\mathbf{L}_G=\mathbf{0}^\top$, and with $\mathbf{1}^\top\mathbf{d}=2M$
yields $a=1/(2M)$. Equation~\eqref{eq:B1} then becomes
$\mathbf{L}_G\mathbf{v}_1=-\mathbf{u}$, with
$\mathbf{u}=\esrc-\mathbf{d}/2M$. Its entries sum to zero, so it is
solved by $\mathbf{v}_1=-\mathbf{L}_G^{+}\mathbf{u}$. Premultiplying~\eqref{eq:B2}
by $\mathbf{1}^\top$ eliminates $\mathbf{v}_2$ in the same way and gives
$(\mathbf{v}_1)_{\src}=a\,\mathbf{d}^\top\mathbf{v}_1+2M\,b$, hence
\begin{equation}
b=\frac{1}{2M}\Big[(\mathbf{v}_1)_{\src}-\frac{\mathbf{d}^\top\mathbf{v}_1}{2M}\Big]
=\frac{\mathbf{u}^\top\mathbf{v}_1}{2M}
=-\frac{\kappa_1}{2M},\qquad
\kappa_1=\mathbf{u}^\top\mathbf{L}_G^{+}\mathbf{u}.
\end{equation}
Therefore
\begin{equation}
\label{eq:app_evals_taylor}
\lambda_1(k)=\frac{k}{2M}\big(1-\kappa_1k\big)+\mathcal{O}(k^3)
\quad\text{as } k\to0 .
\end{equation}
.

The truncated expansion $\frac{k}{2M}(1-\kappa_1k)$ violates properties that
$\lambda_1$ satisfies for all $k>0$: $\lambda_1$ is positive, since
$\mathbf{L}_G+k\,\esrc\esrc^\top$ is positive definite;
increasing, since $d\lambda_1/dk=(\mathbf{v})_{\src}^2/(\mathbf{v}^\top\mathbf{D}_G\mathbf{v})\ge0$;
and bounded, by eigenvalue interlacing. The polynomial becomes decreasing for
$k>1/(2\kappa_1)$ and negative for $k>1/\kappa_1$; for large radial
networks, where $\kappa_1$ grows linearly with size, this occurs within the
realistic range of $k$. The Pad\'e form preserves all three properties. 

We therefore replace~\eqref{eq:app_evals_taylor} by the Pad\'e approximant, a ratio of two first-order polynomials,
\begin{equation}
R(k)=\frac{p_0+p_1k}{1+q_1k},
\end{equation}
whose coefficients are chosen so that its Taylor expansion agrees
with~\eqref{eq:app_evals_taylor} up to second order. The condition $R(0)=0$ gives
$p_0=0$. Expanding the remainder, $R(k)=p_1k-p_1q_1k^2+\dots$, and matching
the coefficients of $k$ and $k^2$ gives $p_1=1/(2M)$ and $q_1=\kappa_1$:
\begin{equation}
\lambda_1(k)\approx\frac{k/2M}{1+\kappa_1k}.
\label{eq:A-pade}
\end{equation}
Unlike the polynomial,~\eqref{eq:A-pade} is positive, increasing, since its
derivative is $\frac{1/2M}{(1+\kappa_1k)^2}$, and bounded for all $k>0$,
while coinciding with the exact eigenvalue to second order. Its accuracy over
the realistic range of $k$ is assessed numerically in
Section~\ref{sec:validation}.
Finally, substituting $\lambda=\omega^2LC/2$ and $k=L/L_g$ into~\eqref{eq:A-pade}
gives
\begin{equation}
\omega_1^2\approx\frac{2}{LC}\cdot\frac{L/L_g}{2M\,(1+\kappa_1L/L_g)}
=\frac{1}{(L_g+\kappa_1L)\,MC}.
\end{equation}




\section{Understanding the role of $\kappa_1$}
\label{ap:kappa}
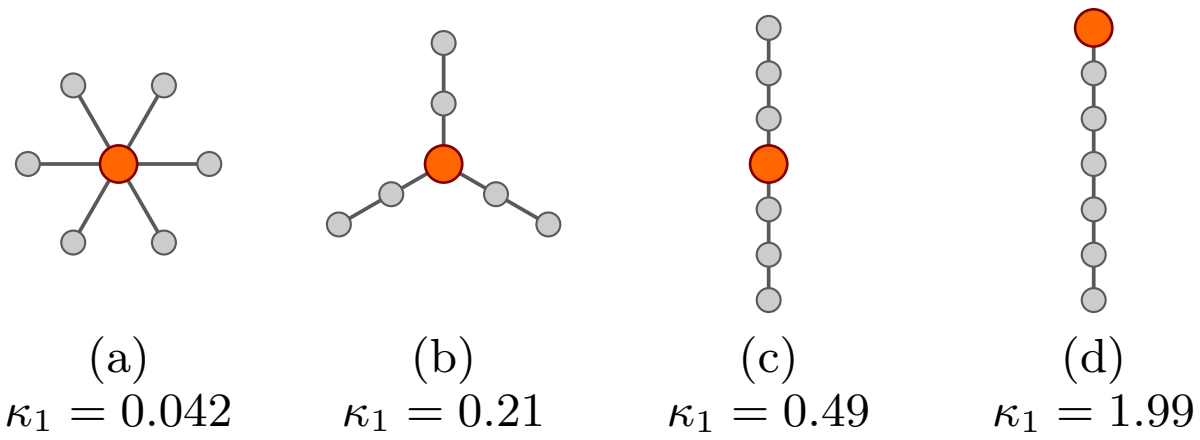
\begin{figure}[t]
\centering
\begin{tikzpicture}[
  bus/.style={circle,fill=gray!40,draw=gray!70!black,line width=0.4pt,
              inner sep=0pt,minimum size=4.5pt},
  src/.style={circle,fill=orange!80!red,draw=red!50!black,line width=0.5pt,
              inner sep=0pt,minimum size=7pt},
  ln/.style={gray!70!black,line width=0.7pt},
  lab/.style={font=\footnotesize}]
\begin{scope}[xshift=0cm]
  \foreach \a in {0,60,...,300} \draw[ln] (0,0) -- (\a:0.6);
  \foreach \a in {0,60,...,300} \node[bus] at (\a:0.6) {};
  \node[src] at (0,0) {};
  \node[lab] at (0,-1.30) {(a)};
  \node[lab] at (0,-1.65) {$\kappa_1=0.042$};
\end{scope}
\begin{scope}[xshift=2.15cm]
  \foreach \a in {90,210,330} \draw[ln] (0,0) -- (\a:0.8);
  \foreach \a in {90,210,330} {\node[bus] at (\a:0.4) {}; \node[bus] at (\a:0.8) {};}
  \node[src] at (0,0) {};
  \node[lab] at (0,-1.30) {(b)};
  \node[lab] at (0,-1.65) {$\kappa_1=0.21$};
\end{scope}
\begin{scope}[xshift=4.30cm]
  \draw[ln] (0,-0.9) -- (0,0.9);
  \foreach \y in {-0.9,-0.6,-0.3,0.3,0.6,0.9} \node[bus] at (0,\y) {};
  \node[src] at (0,0) {};
  \node[lab] at (0,-1.30) {(c)};
  \node[lab] at (0,-1.65) {$\kappa_1=0.49$};
\end{scope}
\begin{scope}[xshift=6.45cm]
  \draw[ln] (0,-0.9) -- (0,0.9);
  \foreach \y in {-0.9,-0.6,-0.3,0,0.3,0.6} \node[bus] at (0,\y) {};
  \node[src] at (0,0.9) {};
  \node[lab] at (0,-1.30) {(d)};
  \node[lab] at (0,-1.65) {$\kappa_1=1.99$};
\end{scope}
\end{tikzpicture}
\caption{Four radial configurations with six identical lines each. The
energizing bus is shown in orange. }
\label{fig:radial}
\end{figure}

We will try here to explain the intuition behind $\kappa_1$ by means of a simple example. Fig.~\ref{fig:radial} shows four radial configurations that energize six identical lines from the same unit: (a)~a star; (b)~three branches of two
lines; (c)~two branches of three lines, i.e., a path energized from its
middle; and (d)~a path energized from one end. Since the number of lines is
the same, the four configurations have the same total charging capacitance
$MC$ and hence require the same reactive power. Although the four configurations are indistinguishable in terms of reactive
power, $\kappa_1$ varies by a factor of almost $50$ between (a) and (d). Configurations (c) and (d) consist of the same lines and differ only
in the location of the energizing bus; this alone changes $\kappa_1$ by a
factor of four. Hence, $\kappa_1$ has a very intuitive interpretation: it measures how far (electrically speaking) the capacitances to be energized are located from the energizing unit.

The previous simple example showed how $\kappa_1$ is affected by the topology, for simple grids with the same amount of nodes. Likewise, it can be explained how $\kappa_1$ scales for large grids, and for certain topologies even analytical formulas can be derived. For compactness, we briefly report that certain compact topologies (such as star and complete graphs) are characterized by $\kappa_1 \rightarrow 0$ as the network grows. On the other hand, radial topologies (more common in grid restoration) have $\kappa_1$ growing linearly with the size of the grid.

\end{appendices}
\section*{Acknowledgment}
This work was supported by the GridForLoads from the European Union’s Horizon Europe programme under Grant Agreement no 101192350.
\bibliographystyle{ieeetr}
\bibliography{bib_resonances}

\end{document}